\documentclass[%
 aip,
 amsmath,amssymb,
 reprint,%
]{revtex4-1}

\usepackage{dcolumn}% Align table columns on decimal point
\usepackage[english]{babel}
\usepackage[utf8]{inputenc}
\usepackage[T1]{fontenc}
\usepackage{etoolbox}
\usepackage{tikz}
\usepackage{xcolor}
\usepackage{graphicx}% Include figure files
\usepackage{bm}% bold math
\usepackage{braket}
\usepackage{float}
\usepackage{mathptmx}
\usepackage[cal=stix]{mathalpha}   % \mathcal = STIX calligraphic, as in the figures
\usepackage{mathrsfs}
\usepackage{subcaption} % For subfigures
\usepackage{caption} % For caption customization
\usetikzlibrary{shapes.geometric, positioning, chains, arrows.meta}
\usetikzlibrary{decorations.pathreplacing, calc}

\makeatletter
\def\@email#1#2{%
 \endgroup
 \patchcmd{\titleblock@produce}
  {\frontmatter@RRAPformat}
  {\frontmatter@RRAPformat{\produce@RRAP{*#1\href{mailto:#2}{#2}}}\frontmatter@RRAPformat}
  {}{}
}%
\makeatother

\begin{document}

\title{Qubit Spin Chains with Synaptic Depression: Dynamical Control of State Transfer}
% Force line breaks with \\
\author{Xavier Laurent}
\author{Irene D'Amico}
\email[Authors to whom correspondence should be addressed: \href{mailto:xfbl500@york.ac.uk}{xfbl500@york.ac.uk} and ]{irene.damico@york.ac.uk}
\affiliation{%
School of Physics, Engineering and Technology and York Centre for Quantum Technologies, University of York, York YO10 5DD, United Kingdom
}

\date{\today}

\begin{abstract}
We study quantum state transfer in a chain of qubits with biologically inspired, dynamically modulated couplings, by incorporating into a quantum spin-chain model the depression component of the synaptic theory of working memory. We show that the period of a chain engineered for single-excitation perfect state transfer can be tuned by more than an order of magnitude by using the interplay of the recovery timescale of synaptic depression with the model parameters.  The balance between  synaptic resources' depletion and recovery of the memory model gives rise, in the qubit chain, to two dynamical regimes: a standard perfect-state-transfer regime at short recovery times, and a delocalisation regime at long recovery times, in which the excitation lingers in the bulk of the chain and the transfer slows. We characterise the resulting flow of information using the quantum mutual information between the ends of the chain and its bulk. The dynamical control is implemented through feedback connected to the instantaneous population of a specific chain site: we show that the choice of feedback site acts as a control knob and may give rise to an additional markedly localised regime characterised by a different period. The memory-model resource release probability provides another, complementary control for the period and type of dynamics of the qubit chain. Overall, we find that combining the working memory and the quantum spin chain models allows fine-tuning of the excitation transfer across the chain, both in terms of transfer time and in terms of calibrating the excitation duty cycle.

\begin{description}
\item[Keywords]
spin chains, neurons, quantum computation, mutual information, synaptic depression
\end{description}
\end{abstract}

\maketitle

\section{\label{sec:intro}Introduction}

A synapse is not a passive wire: its strength depends on its own recent activity, weakening with use and recovering with rest~\cite{Tsodyks1997,Abbott:2004}. In a chain of qubits -- a `spin chain' -- engineered for quantum state transfer, by contrast, the couplings between qubits are either fixed by design or driven by an external control field. Here we ask what happens when the couplings of such a chain are allowed to respond as if they were part of a synapse.

Spin chains, mapping onto linear arrays of interacting quantum bits, are an important model for quantum information processing~\cite{Bose:2007}. They can transfer quantum information along their entire length through the inherent dynamics of the governing Hamiltonian~\cite{Bose:2003,Christandl:2004,Albanese:2004}, without the frequent switching of connections required by gate-based approaches, and can also be used to generate and distribute entanglement~\cite{Ramirez:2015,Estarellas:2020,Estarellas:2017,Alsulami:2022} or to perform quantum gates~\cite{YungBose:2005,Kay:2010}. Uniform, time-independent couplings suffer from a decay of fidelity with chain length (see, e.g., Ref.~\cite{wreo20556}), so to counteract this a variety of proposals have been developed for efficient transport over arbitrary lengths~\cite{Alsulami:2022, Estarellas:2020,
Riegelmeyer:2020, Estarellas:2017b, Alsulami2024, Osborne2004, Lorenzo:2013, Ohshima2007, Burgarth:2005}. Some of these achieve \textit{perfect state transfer} (PST), with unit fidelity, by careful engineering of the couplings between adjacent spins~\cite{Kay:2010, Albanese:2004, Nikolopoulos2004, Christandl:2004}. Recent work has extended this picture to the transfer of multi-qubit and interacting-qubit states~\cite{Apollaro:2022}, to non-deterministic protocols that circumvent the nominal speed limit for perfect transfer~\cite{Xie:2023}, and to quasi-perfect transfer in \emph{uniformly} coupled chains, obtained by tuning on-site energies alone~\cite{Bezaz:2025}. Experimentally, such chains can be realised with quantum dots~\cite{Loss:1998, Amico:2006, Burkard:2023}, trapped ions~\cite{Brown:2016, Blatt:2012}, superconducting qubits~\cite{Berggren:2004, Devoret:2013}, nitrogen-vacancy centres in diamond~\cite{Childress:2006}, neutral atoms in optical lattices~\cite{Mandel:2003} and optical waveguide arrays~\cite{PerezLeija:2013, Chapman:2016}, with site-resolved control energies and couplings established in semiconductor quantum dots~\cite{Burkard:2023} and proposed for neutral-atom arrays~\cite{Li:2022}.

\begin{figure}
    \centering
    \includegraphics[width=0.9\linewidth]{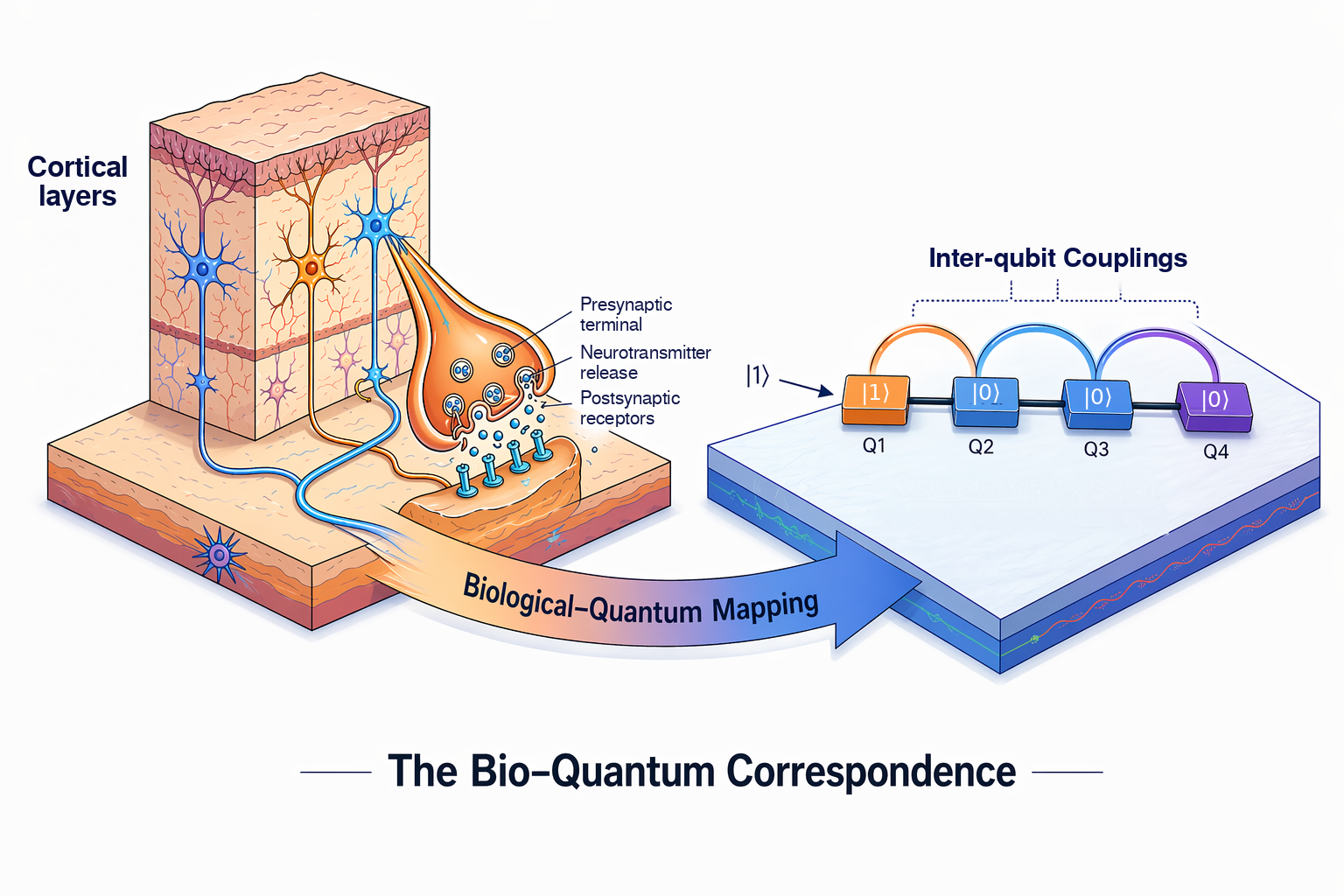}
\captionsetup{justification=raggedright,singlelinecheck=false}
\caption{Neurons (left) and spin chain of qubits (right). The biological synapse, where neurotransmitter release mediates communication between neurons across cortical layers, is mapped onto inter-qubit couplings $\Omega_{i,i+1}$ that are dynamically modulated by the synaptic depression variable $r(t)$. The excitation $|1\rangle$ injected on qubit $Q_1$ plays the role of a presynaptic firing event, and its propagation along the chain mirrors signal transmission through a neural pathway. Illustration generated with the assistance of generative AI.}
    \label{fig:Neurons}
\end{figure}

In models of neural populations, synapses are not passive links: the transmission of information encoded in the neurons' firing patterns is a
highly non-linear process, shaped by the trafficking and recycling of neurotransmitter at the synapse, and this dynamics influences properties such
as storage capacity and the emergence of dynamic memory~\cite{Torres2013}.
Quantum analogues of the neuron itself already exist, with a perceptron-like neuron implemented on a superconducting processor~\cite{Tacchino:2019}, and
synaptic plasticity has been engineered in classical neuromorphic devices such as synaptic transistors~\cite{Yan:2023}. A quantum analogue of the
dynamic synapse (Fig.~\ref{fig:Neurons}) is much less explored.

Following a synaptic approach, Torres and Manzano~\cite{Torres:2022} employed classical neural-network behaviours in a simple two-qubit quantum model and investigated its dynamical and entanglement properties. Their motivation was to understand how such mechanisms can be utilised within Quantum Neural Networks (QNNs)~\cite{Abbas:2021}.

Building upon their findings and methods, we extend the model to an $N$-qubit perfect-state-transfer (PST) spin chain, and incorporate synaptic depression from the Mongillo–Barak–Tsodyks description of short-term plasticity~\cite{Mongillo:2008}. Moving from two qubits to a proper chain is not merely incremental: several of the phenomena reported below cannot occur in the two-qubit setting, because a two-qubit chain has no distinction between inner (bulk) and end sites, no competing delocalisation pathways, and no non-trivial choice of feedback location.

A summary of key findings is as follows. First, the interplay between depletion and recovery of the synaptic resource gives rise to two distinct dynamical regimes, a standard PST~\cite{ Nikolopoulos2004, Christandl:2004} regime and a `delocalisation' regime, with the transfer time strongly increasing in the latter regime. Second, the choice of which qubit drives the stochastic feedback acts as a quantum control knob, capable of switching between the delocalisation and a markedly localised regime, different from `standard' PST, again altering the transfer period. Third, the baseline release probability can also be used -- and in tandem with the synaptic depression variable -- to regulate the desired transfer time across the quantum spin chain. In the process, we show that the chain's bulk can be cast as the quantum analogue of the neuronal synapses, but also discuss the limitations of the analogy between the quantum and biological dynamics.

\section{\label{sec:STSPmodel}Short-Term Synaptic Plasticity}

\subsection{\label{sec:STSPlasticity}Classical Model}

The dynamical control employed in this work is inspired by a specific type of working memory model. Working memory is the cognitive system that enables us to retain and manipulate information over short periods of time~\cite{Cowan:2008}. It is regarded as a fundamental cognitive process and is essential for various tasks, including language comprehension, learning, and reasoning.

The synaptic theory of working memory~\cite{Mongillo:2008} proposes that this temporary storage of information is accomplished through changes in the synaptic strength between neurons. This could be interpreted as the information being temporarily stored in the synapse~\cite{Stokes:2015, Rose:2016}.
On short timescales, of the order of tens of milliseconds to seconds, synaptic modifications are mostly dependent on presynaptic activity only. This form of short-term plasticity has been proposed to influence the computational aspects~\cite{Abbott:2004} of classical neural networks, such as the maintenance of short-term memory~\cite{Barak:2007}.

The Mongillo–Barak–Tsodyks (MBT~\cite{Mongillo:2008}) working memory model captures both synaptic facilitation and depression with few parameters. In this work we retain only the depression component, which is the mechanism we map onto the spin-chain couplings.

Synaptic depression is modelled by the dynamic variable~$r$, which represents the fraction of available neurotransmitter resources. Each presynaptic spike depletes~$r$ by releasing an amount~$U r$ of resources, proportional to the (fixed) baseline release probability~$U$; on average, each spike therefore uses a fraction~$U$ of the resources available at that moment. Between spikes, $r$ recovers toward unity with characteristic time~$\tau_d$. The depression dynamics are governed by
\begin{equation}\label{eq:depression}
\frac{dr}{dt} = \frac{1 - r}{\tau_d} - U\,r\,\sum_{sp}\delta(t - t_{sp}),\end{equation}
where \(t_{sp}\) denote the times at which presynaptic spikes arrive at the synapse. By solving this equation for $r$, the model reproduces the resource-depletion and recovery cycle characteristic of depressing synapses in the brain~\cite{Mongillo:2008}. The recovery timescale $\tau_d$ is the main control parameter that will be shown to tune the period associated to the chain dynamics by more than an order of magnitude. The release probability $U$ provides a second, complementary control (Appendix~\ref{app:U}).

\subsection{\label{sec:quantum_tm_model}Quantum Model}

We here describe how the classical model for short-term synaptic plasticity can be extended to a quantum system of state $\rho(t)$ and Hamiltonian $H$.  To this end, we have adapted the approach proposed by Torres and Manzano~\cite{Torres:2022}, as described below. 

The model follows the equations
\begin{equation}\label{eq:Liouville}
\frac{d\rho(t)}{dt} = -\,i\,\bigl[\hspace{0.25em}H(r(t)),\,\rho(t)\bigr],
\end{equation}
\begin{equation}
\frac{\mathrm{d} r(t)}{\mathrm{d} t} = \frac{1 - r(t)}{\tau_d} - U\,r(t)\,s(t),
\label{eq:r_dynamics1}
\end{equation}
in which non-linearity is introduced through stochastic feedback updates of the variable $s(t)$, while maintaining unitary quantum evolution. Throughout this work we adopt natural units with $\hbar = 1$, so that energies and rates share the dimension of inverse time.

Equation~(\ref{eq:r_dynamics1}) mimics the original classical model, with the difference that the spikes in the depression dynamics are now driven by the stochastic variable $s$. The full feedback-controlled model therefore consists of a unitary density-matrix evolution generated by a time-dependent Hamiltonian, coupled to classical stochastic updates of the synaptic variable.

In the quantum version of the MBT model, we implement a non-linear feedback mechanism that responds to the flow of information across the chain. In Ref.~\cite{Torres:2022}, two approaches are considered: a unitary evolution based on the average population of a given qubit, and a stochastic approach based on an actual measurement of that population followed by wave-function collapse. We choose to follow an intermediate method, as explained below.

As in the original paper, we use the stochastic variable $s$, which is updated at times $t_m = m\,\Delta t$, where $\Delta t = 0.01$, and depends on the local population 
of a specific qubit as 
\begin{equation}
s(t) = s_m \quad \text{for } t_m \le t < t_{m+1}
\label{eq:s_time}
\end{equation}
with
\begin{equation}
s_m =
\begin{cases}
  1 & \text{if } x_m < P_j(t_m) = \langle \sigma^{+}_{j}\sigma^{-}_{j} \rangle_{t_m},\\
  0 & \text{otherwise},
\end{cases}
\label{eq:s_update}
\end{equation}
where each $x_m$ is drawn independently from the uniform distribution on $[0,1]$ and
$j$ is the ``feedback site'' of the chain. Here $\sigma^+_j = |1\rangle\langle 0|_j$, so that $n_j = \sigma^+_j\sigma^-_j = |1\rangle\langle 1|_j = (1-\sigma^z_j)/2$ is the local population of qubit $j$.

The process described in Eq.~(\ref{eq:s_update}) mimics a measurement~\cite{Torres:2022}. However, we do not collapse the wave function. Instead, the sampled result is fed back via the variable $s$ to influence the dynamics of the synaptic variable and hence the coupling strengths. The idea is that the resulting simulation dynamics for $\Omega_{i,i+1}f(t)$ can be recorded and subsequently used to drive the corresponding physical system in a laboratory setting. In this way, the dynamics observed in our simulations could be replicated by a physical system. Essentially, the simulation can be employed as a control protocol for the physical system. This approach has two benefits. First, it may simplify experimental setups by removing the need for frequent real-time measurements of the physical system. Second, in the simulation itself, it removes the need to average over the many possible trajectories produced by repeated wave-function collapses.

We will apply this model to quantum spin chains.

\section{\label{sec:QSM}Quantum Spin Chain Model}

We consider a linear spin chain with nearest-neighbour interactions, as described by the time-dependent XY Hamiltonian

\begin{align}
H_{XY}(t) &= \frac{1}{2} \sum_{i=1}^{N-1} \Omega_{i,i+1}f(t) \left( \sigma_x^i \sigma_x^{i+1} + \sigma_y^i \sigma_y^{i+1} \right) 
,
\label{eq:timedependentH} 
\end{align}
where $N$ is the total number of spins (qubits), and  $\sigma_x^i$, $\sigma_y^i$ are the Pauli operators acting on spin $i$. 
Here $\Omega_{i,i+1}$ denotes the spatial modulation of the interaction strength between neighbouring spins, while $f(t)$ gives its time dependence. 

To implement the Short-Term Synaptic Plasticity (STSP) quantum model, the time-dependent coupling entering the Hamiltonian~\eqref{eq:timedependentH} is given by
\begin{equation}
  f(t) = r(t)
  \label{eq:coupling_depression}
\end{equation}
where $r(t)$ is the synaptic depression variable whose dynamics are specified in Eq.~\eqref{eq:r_dynamics1}. 

%\subsection{\label{sec:PST}Perfect State Transfer}

Regarded as the ``perfect wire'' for quantum data transmission,  chains engineered for perfect state transfer (PST) are ideal for studying transport deterioration like Anderson localisation~\cite{ronke2016}. To this end, as we are interested in understanding how depression may alter information transfer and retrieval across the chain, we consider parameters that, for a constant $f(t) = c$, would lead to PST across the chain~\cite{Nikolopoulos2004, Christandl:2004}, that is
\begin{equation}
    \Omega_{i,i+1} = \Omega \sqrt{i(N-i)}.
    \label{eq:PST}
\end{equation}

We set $\Omega = 0.05$, with $\tau_d$, $U$ and $\Delta t$ expressed in the same (arbitrary) time and inverse-time units. These couplings lead to perfect revivals of an excitation (signal) injected in the first qubit with a period $2t^0_{\rm PST}$, and to perfect periodic transfer of that excitation to the opposite end of the chain at times $(2n+1)t^0_{\rm PST}$, $n\in\mathbb{N}_0$. The transfer (or mirror) time is given by
\begin{equation}
   t^0_{\rm PST} = \frac{\pi}{2\Omega}.
\end{equation}

With the choice of Eq.~(\ref{eq:coupling_depression}), the coupling carries only the available-resource fraction \(r(t)\); the baseline release probability \(U\) enters solely through the depletion term of Eq.~\eqref{eq:r_dynamics1}, where it sets the rate at which \(r\) is consumed while the feedback site is firing. In the limit \(\tau_d \to 0\), the resource recovers instantly, \(r \to 1\), and the chain returns to the unperturbed perfect-state-transfer dynamics.

We focus on chains with an odd number of qubits $Q_1, Q_2, \dots, Q_N$, $N=2M-1$, so that $Q_M$ is the central site. The dynamics is initialised by exciting the first qubit $Q_1$ to a state $  |1\rangle =\begin{pmatrix}0 \\ 1
\end{pmatrix}
$ (injected excitation) with the rest of the qubits in state  $ |0\rangle =\begin{pmatrix}1 \\ 0
\end{pmatrix}
$.
The dynamics is then restricted to the single excitation sector $\{|i\rangle\}$, which is preserved by $H_{XY}(t)$, where we have used $|i\rangle$ as a shorthand for the $N$-qubit state in which the $i$-th qubit is in the excited state $|1\rangle$, while all other qubits remain in the state $|0\rangle$. We will indicate the corresponding vacuum state, with no excitation, by $|\mathbf{0}\rangle$.

\begin{figure}
\centering
\begin{tikzpicture}[start chain=going right, node distance=0.4cm,
    q/.style={on chain, circle, draw, minimum size=0.95cm, inner sep=1pt},
    dots/.style={on chain}]
    \node[q, fill=red!30]  (Q1) {\tiny$Q_1$};
    \node[q]               (Q2) {\tiny$Q_2$};
    \node[dots]            (d1) {$\cdots$};
    \node[q, fill=blue!12] (Q5) {\tiny$Q_M$};
    \node[dots]            (d2) {$\cdots$};
    \node[q]               (Q8) {\tiny$Q_{2M-2}$};
    \node[q]               (Q9) {\tiny$Q_{2M-1}$};
    \draw (Q1.east)--(Q2.west); \draw (Q2.east)--(d1.west);
    \draw (d1.east)--(Q5.west);  \draw (Q5.east)--(d2.west);
    \draw (d2.east)--(Q8.west);  \draw (Q8.east)--(Q9.west);
    \node[above=5pt of Q1, font=\scriptsize] {input};
    \node[above=5pt of Q9, font=\scriptsize] {output};
    \node[above=5pt of Q5, font=\scriptsize, align=center] {feedback\\site};
    \draw[decorate, decoration={brace, amplitude=6pt, mirror}, thick]
        ([yshift=-2pt]Q2.south west) -- ([yshift=-2pt]Q8.south east)
        node[midway, below=8pt, font=\scriptsize]
        {bulk (synapse)};
\end{tikzpicture}
\captionsetup{justification=raggedright,singlelinecheck=false}
\caption{Spin chain with the single excitation initially on the input end $Q_1$ (pink). The end sites $Q_1$ and $Q_{2M-1}$ form the ``ends'' subsystem, while the interior sites $Q_2,\dots,Q_{2M-2}$ form the bulk; the bulk plays the role of the synapse that holds the information depending on depression, with occupation $P_B=\sum_{i=2}^{2M-2}P_{i}$. Unless stated otherwise, the stochastic feedback that drives the depression variable $r(t)$ is taken from the central site $Q_M$.}
\label{fig:9circle_chain}
\end{figure}
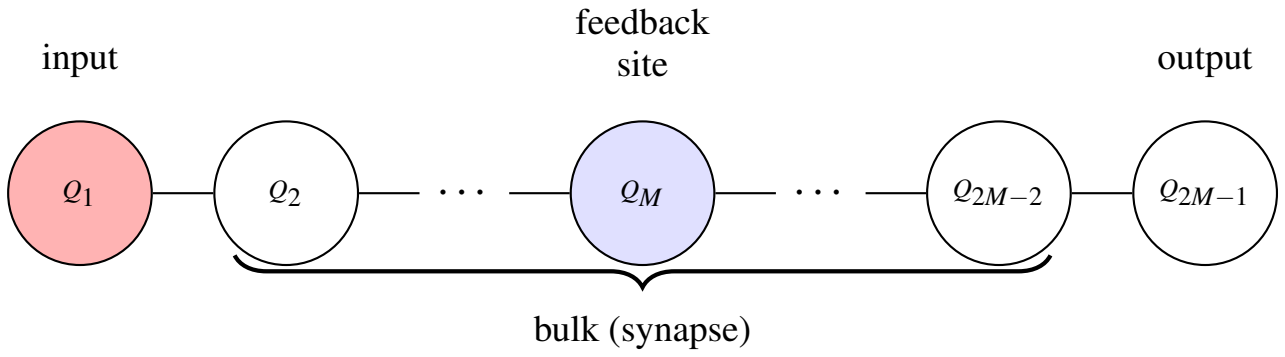

The two end sites $Q_1$ -- the input site -- and $Q_N$ -- the output site -- define the ``ends'' subsystem, while the other sites form the bulk (see Fig.~\ref{fig:9circle_chain}). We will show that the bulk plays a role akin to the synapse that may inhibit the information flow depending on the depression level. Unless stated otherwise, the stochastic feedback that drives the depression variable $r(t)$ is taken from the central site $Q_M$.

\subsection{\label{sec:mutual_information}Mutual information in the spin chain}

To characterise how information flows between different parts of the chain we
use the quantum mutual information, which quantifies the total (classical plus
quantum) correlations shared between two subsystems $X$ and $Y$
\begin{equation}
  \mathcal{I}(X\!:\!Y) = S(\rho_X) + S(\rho_Y) - S(\rho_{XY}),
  \label{eq:mi_def}
\end{equation}
where $S(\rho) = -\mathrm{Tr}\,\rho\log_2\rho$ is the von Neumann entropy in
bits. 

The chain is partitioned into the input end $Q_1$, the bulk $B=\{Q_2,\dots,Q_{N-1}\}$ and the output end $Q_N$, with the corresponding reduced density matrices $\rho_1$, $\rho_B$ and $\rho_N$ having, in the site basis, a two-block (zero and single-excitation) structure. 

For any generic single-excitation state $\vert{}\psi\rangle = \sum_{i=1}^N \psi_i \vert{}i\rangle$, it will then be
\begin{equation}
\rho_{B} = p_e\, \vert{}\mathbf{0}\rangle\langle\mathbf{0}\vert{}
 + \sum_{i=2}^{N-1} \sum_{j=2}^{N-1} \psi_i \psi_j^* \vert{}i\rangle\langle j\vert{},
\end{equation}
with only two non-zero eigenvalues, $p_e = \vert{}\psi_1\vert{}^2 + \vert{}\psi_N\vert{}^2 = P_1+P_N$
and $P_B = \sum_{i=2}^{N-1} \vert{}\psi_i\vert{}^2 = 1-p_e$, the probabilities of having no excitation or exactly one excitation in the bulk, respectively. We refer to $p_e$ as the end population, since it is the fraction of the excitation residing at the ends. Similarly, the eigenvalues of $\rho_{1(N)}$ are $P_{1(N)}$ (excitation on site $1$ or $N$) and $1-P_{1(N)}$ (no excitation).

Because of this, the von Neumann entropy of each partition reduces to a binary entropy $H_2(x) = -x\log_2 x - (1-x)\log_2(1-x)$ of the probability that that partition is occupied. Using that, for overall pure states $(\rho)$, $S(\rho_{2...N})=S(\rho_1)$ and $S(\rho_{1...(N-1)})=S(\rho_N)$, 
Eq.~\eqref{eq:mi_def} then gives
\begin{align}
  \mathcal{I}(Q_1\!:\!B) &= H_2(P_1) + H_2(P_B)
                            - H_2(P_N), \label{eq:mi_q1b}\\
  \mathcal{I}(B\!:\!Q_N) &= H_2(P_N) + H_2(P_B)
                            - H_2(P_1). \label{eq:mi_bqn}
\end{align}
Two derived quantities follow. The sum is the ends-vs-bulk mutual information 
\begin{equation}
    \mathcal{I}_{\mathrm{eb}} = \mathcal{I}(Q_1\!:\!B) +
\mathcal{I}(B\!:\!Q_N) = 2H_2(P_B),
\end{equation}
which vanishes when the excitation is wholly on the ends or wholly in the bulk and reaches $2$ bits when the two are equally shared. Whenever $P_B>0$, the sign of the difference of 
 Eq.~(\ref{eq:mi_q1b}) and Eq.~(\ref{eq:mi_bqn})
\begin{equation}
\Delta\mathcal{I} = \mathcal{I}(Q_1\!:\!B) - \mathcal{I}(B\!:\!Q_N) =
2[H_2(P_1) - H_2(P_N)],
\end{equation}
identifies which end qubit holds the larger share of the excitation.

\section{Method}

We utilise the density matrix formalism to model the system's evolution. The fourth-order Runge--Kutta method is applied to solve the synaptic evolution equation used in the quantum-feedback model, Eq.~(\ref{eq:r_dynamics1}), and to integrate the Liouville--von Neumann equation, Eq.~(\ref{eq:Liouville}), which governs the time evolution of the density matrix $\rho(t)$ under the time-dependent Hamiltonian. 

At each discrete time step $\Delta t$, which serves both as the integration step and as the interval at which $s(t)$ is redrawn, the derivative is evaluated via the commutator $[H_{XY}(t),\,\rho(t)]$.

Since $s(t)$ is drawn independently at each such interval, every trajectory is a distinct stochastic realisation. Unless stated otherwise, reported values are read from a single realisation, with the pseudorandom stream fixed by a seed so that every figure is exactly reproducible.

Under a time-independent Hamiltonian (i.e., with $r(t)$ held constant), the excitation  undergoes perfect periodic transfer between the first and last qubits in the chain, akin to a long-distance Rabi oscillation. This scenario serves as the baseline from which we explore the effects of introducing a time-dependent drive through the depression variable $r(t)$. We also investigate how varying the strength and characteristic time of depression $\tau_d$ influences the system's dynamics. In particular, we focus on whether and how the perfect state transfer regime is altered.

To monitor the propagation of excitation through the chain, we compute the excitation probability of the $i$-th qubit at time $t$ as 
$P_{i}(t) = \langle i| \rho(t) |i\rangle$.

\section{Results}
We present a series of results exploring the dynamics of $N$-qubit spin chains. Except where otherwise stated, numerical results are obtained for $N=9$, with middle feedback site, $M=5$, $U = 0.5$, and $\Omega = 0.05$ (i.e. $t_{\rm PST}^{0}=31.42$).

We first characterise the flow of information across the chain in the short term, using the quantum mutual information between the ends and the bulk. This allows us to establish a parallel between the role of synapses in STSP and of the bulk of the chain.
Afterwards, we examine the effect of depression dynamics over longer times and show how standard periodic PST is affected by depression.  We then explore the impact of the feedback site on the chain's dynamics, and finally how the period scales with chain length. The additional role of the release probability $U$ is treated separately in Appendix~\ref{app:U}.

\subsection{\label{sec:mi_results}Information flow across the chain: the chain’s bulk as a synapse}

\begin{figure}
  \centering
  \includegraphics[width=\linewidth]{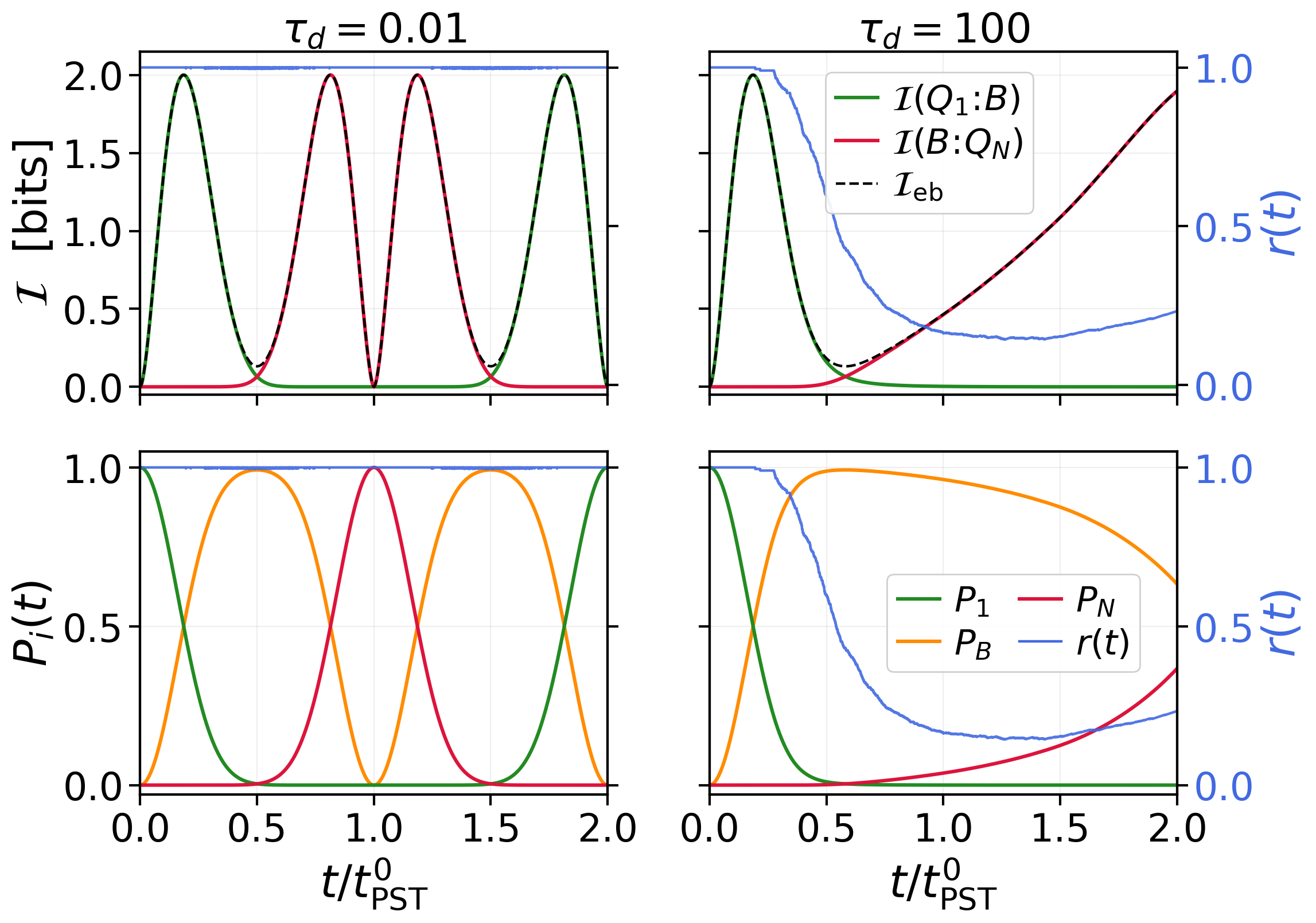}
   \captionsetup{justification=raggedright,singlelinecheck=false}
   \caption{Upper panels: Mutual information between each chain end and the bulk,
$\mathcal{I}(Q_1\!:\!B)$ (green), $\mathcal{I}(B\!:\!Q_N)$ (crimson) and $\mathcal{I}_{\mathrm{eb}}$ (black dashed), for $N=9$ versus time; Lower panels: end and bulk populations $P_1$, $P_B$, $P_N$ versus time; all quantities are plotted together with the resource variable $r(t)$ (blue, right $y$-axis) over one unperturbed PST period, in the near-unperturbed ($\tau_d=0.01$, left) and depressed ($\tau_d=100$, right)
regimes. Since only one chain end is appreciably occupied at any time, the 
envelope of $\mathcal{I}(Q_1\!:\!B)$, $\mathcal{I}(B\!:\!Q_N)$ follows almost everywhere  the ends-vs-bulk mutual information $\mathcal{I}_{\mathrm{eb}} = 2H_2(p_e)$. Single stochastic trajectory, feedback on $Q_5$, $U=0.5$, $\Omega=0.05$.}
  \label{fig:mi_N9}
\end{figure}

We use the mutual information of Sec.~\ref{sec:mutual_information} to locate where the information resides as the excitation propagates. Figure~\ref{fig:mi_N9} shows
$\mathcal{I}(Q_1\!:\!B)$, $\mathcal{I}(B\!:\!Q_N)$ and $\mathcal{I}_{\mathrm{eb}}$, for $N=9$, over one unperturbed PST period $2t^0_{\rm PST}$ (upper panels), together with $P_1$, $P_B$, $P_N$  (lower panels) and $r(t)$, in the near-unperturbed ($\tau_d=0.01$, left) and depressed ($\tau_d=100$, right) regimes. Since only one end carries appreciable population at any time,  almost everywhere either $\mathcal{I}(Q_1\!:\!B)\approx 0$ or $\mathcal{I}(B\!:\!Q_N)\approx 0$, with their envelope tracing their sum $\mathcal{I}_{\mathrm{eb}}=2H_2(P_B)=2H_2(p_e)$, with $p_e = P_1+P_N$ the fraction of the excitation residing on the two ends. 

In the near-unperturbed regime the excitation  relays from $Q_1$ through the bulk to $Q_9$ and back. It is fully localised on the input end at $t=0$ ($p_e=1$, $P_B=0$), sits almost entirely in the bulk a quarter of a period later ($P_B\simeq0.99$, $p_e\simeq0.01$), refocuses fully on the output end at the mirroring time $t\approx t_{\rm PST}^{0}$ ($P_N=1$, $p_e=1$), and returns to $Q_1$ at $t\approx2 t_{\rm PST}^{0}$. Because $p_e$ sweeps the full range $[0,1]$, it crosses $p_e=\tfrac12$ four times per round trip, so $\mathcal{I}_{\mathrm{eb}}$ executes four clean hand-offs between ends and bulk, rising there to the theoretical maximum of $2$ bits, while returning to zero whenever the excitation is momentarily localised (on an end, or wholly in the bulk). The mutual information thus oscillates in step with the transfer, marking each hand-off between the ends and the bulk.

Under strong depression the picture changes qualitatively. The depleted resource $r(t)$ (blue curves, right $y$-axis) slows the hand-off, so within a single unperturbed period the excitation leaves $Q_1$ for the bulk, but then lingers there: $P_B$ stays above $0.5$ for roughly $91\%$ of the period (against $\sim\!63\%$ in the near-unperturbed case) and averages $\simeq0.82$. The transfer no longer completes within one unperturbed period; 
%since $T_{\mathrm{tr}}\simeq2.4\,(2 t_{\rm PST}^{0})$ at $\tau_d=100$: for the trajectory shown, 
in fact, by $t = 2 t_{\rm PST}^{0}$, the output end population reaches only $P_N\simeq0.37$, with $\mathcal{I}_{\mathrm{eb}}$ climbing slowly towards $2$ ($\mathcal{I}_{\mathrm{eb}}\simeq1.90$ at $t=2 t_{\rm PST}^{0}$) rather than executing the repeated clean $0\!\rightarrow\!2\!\rightarrow\!0$ relays of the near-unperturbed case. This behaviour can be understood from Eqs.~(\ref{eq:r_dynamics1}) and (\ref{eq:s_update}): the initial dynamics is unaffected as the population in the feedback (middle) site is $P_M\approx 0$ leading to $d r(t)/dt \approx 0$ and $r(t)\approx 1$; however, as the excitation transfers toward the middle of the chain and $U\tau_d\gg 1$,  $d r(t)/dt \approx -U r(t) s(t)$ and $r(t)$ decays exponentially, depressing the spin-spin couplings and temporarily trapping the information within the bulk.

\subsection{\label{sec:Periodic}Standard PST and long-term periodic behaviour }

\begin{figure}
    \centering
    \includegraphics[width=1\linewidth]{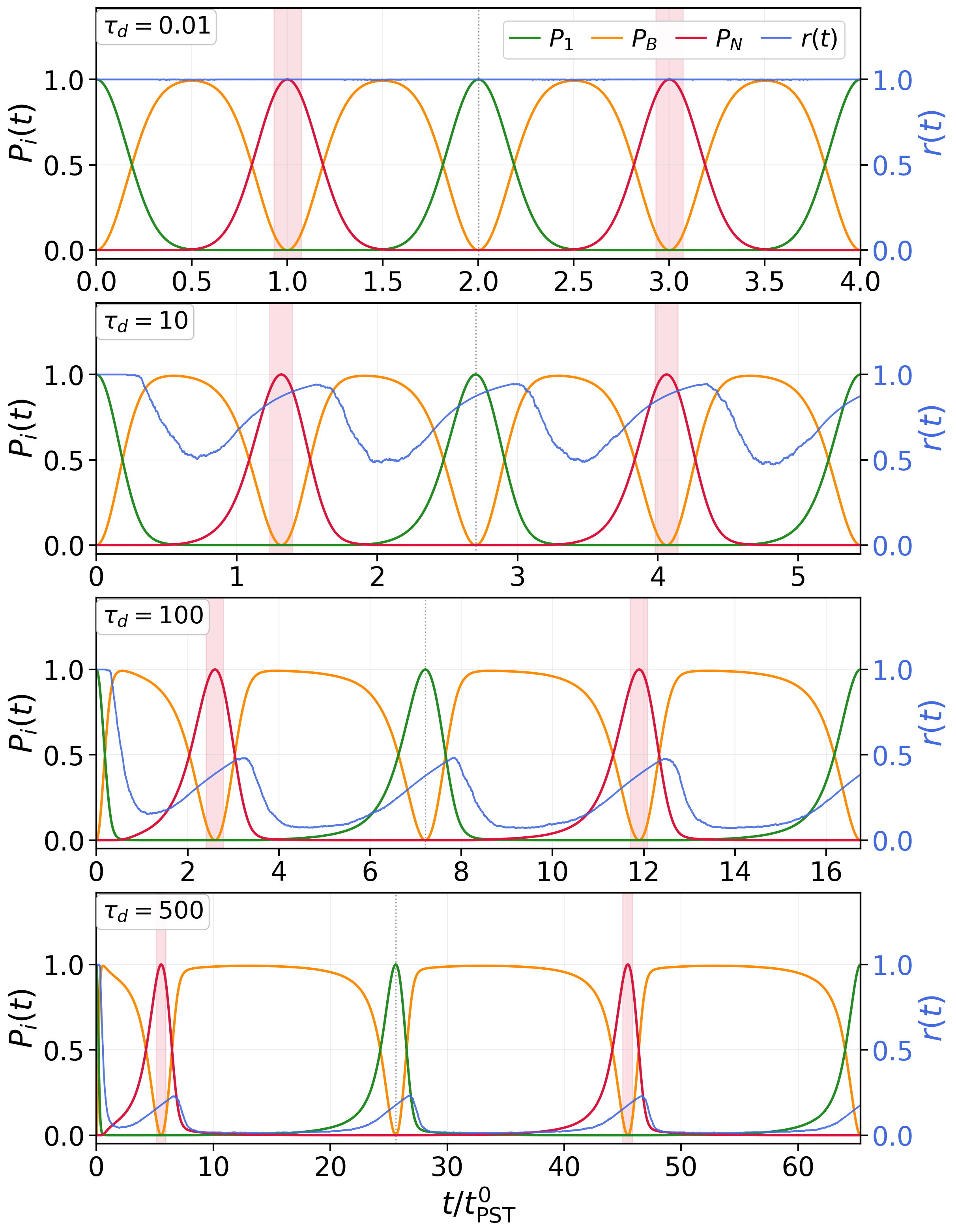}
    \captionsetup{justification=raggedright, singlelinecheck=false}
\caption{Readout in the $N=9$ chain: the signal is written on $Q_1$ and read out at $Q_9$. Shaded pink bands mark the readout window $P_N\geq 0.9$. The populations $P_1$ (input, green), $P_B$ (bulk, orange) and $P_N$ (output, crimson) are shown together with the resource variable $r(t)$ (blue) over two periods, for four depression timescales: the near-unperturbed case ($\tau_d=0.01$, top; standard PST regime); two intermediate cases ($\tau_d=10$ and $\tau_d=100$; intermediate and delocalisation regimes), and the strongly depressed case ($\tau_d=500$, bottom). The first transfer at $Q_9$ occurs at $t/t^{0}_{\mathrm{PST}}=1.00$, $1.32$, $2.60$ and $5.54$ for $\tau_d=0.01$, $10$, $100$ and $500$ respectively, and $P_N\geq 0.9$ for $7.3\%$, $6.1\%$, $4.0\%$ and $2.1\%$ of the period (duty cycle averaged over periods 2 to 4, the first, transient, period being discarded). Parameters: feedback on $Q_5$, $U=0.5$, $\Omega=0.05$.
}
    \label{fig:memory_N9}
\end{figure}

We examine the effect of synaptic depression, for depression recovery timescales $\tau_d = 0.01$, $10$, $100$ and $500$. Figure~\ref{fig:memory_N9} tracks the two end populations $P_1$ and $P_N$ together with the total bulk occupation $P_B = \sum_{j=2}^{8} P_j$, alongside the depression variable $r(t)$.

It can be observed that, after an initial transient, the dynamics settles on a periodic pattern across all levels of depression. However, the period changes substantially, growing by a factor of about $20$ between the weak- and strong-depression cases, from $2 t_{\rm PST}^{0}$ at $\tau_d=0.01$ to $39.4\,t_{\rm PST}^{0}$ at $\tau_d=500$. Conversely, the fraction of each period over which the excitation is localised ($P_i(t)$ close to 1) at one of the end qubits diminishes with increasing $\tau_d$. Hence, we refer to the low-$\tau_d$ regime as the \textit{standard PST regime}, where the first term on the right-hand side of Eq.~(\ref{eq:r_dynamics1}) dominates. Here in fact, the initial condition $r(0)=1$ leads to $r(t)\approx 1$ at all times (akin to the unperturbed dynamics).
In the regime associated with high $\tau_d$ values, the wave function is spread across the bulk for most of the time. It is referred to as the \textit{delocalisation regime}, where the second term in Eq.~(\ref{eq:r_dynamics1}) dominates leading to spin-spin couplings almost always strongly depressed.
We will quantify and further discuss these regimes below.

The long-term periodic pattern is due to the spin-couplings' time-dependence being a global factor  in Eq.~(\ref{eq:timedependentH}) with $H_{XY}(t) = r(t)H_0$, where $H_0$ is Eq.~(\ref{eq:timedependentH}) with $f\equiv1$. As $[H_{XY}(t_1),H_{XY}(t_2)]=0$ for any $t_1,~t_2$, it can be shown that in this case site excitation probabilities can be written as 
\begin{equation}
   P_j(t) = \left\vert \langle j \vert e^{-i \Theta(t) H_0} \vert 1 \rangle \right\vert^2
          = \left\vert \sum_{k=1}^{N} \phi_k(j)\, \phi_k^*(1)\, e^{-i \lambda_k \Theta(t)} \right\vert^2
\end{equation}
with 
\begin{equation}
\Theta(t) = \int_0^t r(t') dt',
\end{equation}
$\lambda_k$ eigenvalues and $\vert{}\phi_k\rangle = \sum_j \phi_k(j) \vert{}j\rangle$ the corresponding eigenvectors of $H_0$. 
The system evolution is then following the unperturbed evolution but evaluated at the rescaled time
$\Theta(t)$. Depression therefore does not alter the sequence of states visited by the chain, only the rate at which they are traversed.

From the spatial symmetry of the eigenvectors of $H_0$ and its equispaced spectrum~\cite{Christandl:2004}, it follows that PST between the chain ends occurs whenever $\Theta(t)=(2n+1)\,t^{0}_{\rm PST}$. Since $r(t)>0$,
$\Theta(t)$ is strictly increasing, so a unique time $\tilde t_n$ can be associated with each transfer,
\begin{equation}
  \Theta(\tilde t_n) = (2n+1)\, t^{0}_{\rm PST}, \qquad n\in\mathbb{N}_0,
  \label{eq:Theta_condition}
\end{equation}
with $\tilde t_{n+1}>\tilde t_n$. Successive arrivals on $Q_N$ are separated by a full round trip, so $\tilde t_{n+1}-\tilde t_n$ is the recurrence period. This generalises the unperturbed condition of Sec.~\ref{sec:QSM}, recovered for $r\equiv1$ with
$\tilde t_n=(2n+1)\,t^{0}_{\rm PST}$.

The unperturbed dynamics is periodic and drives the time dependence of $r(t)$ through $P_M(t)$: after an initial transient, $r(t)$ and the excitation dynamics
synchronise, so that $\tilde t_{n+1}-\tilde t_n$ settles to an approximately constant recurrence period $2T_{\mathrm{tr}}$, with $T_{\mathrm{tr}}$ the transfer time, and the perturbed chain becomes effectively periodic. 

Because $r(t)$ is stochastic, cycle-averaged quantities will be obtained by discarding the first (transient) period and averaging over the next three, or the next five for the recurrence period of Sec.~\ref{sec:period_scaling}.

\subsection{\label{sec:Periodic3} Tunable transfer time and related duty cycle}

\begin{figure}
\includegraphics[width=\linewidth]{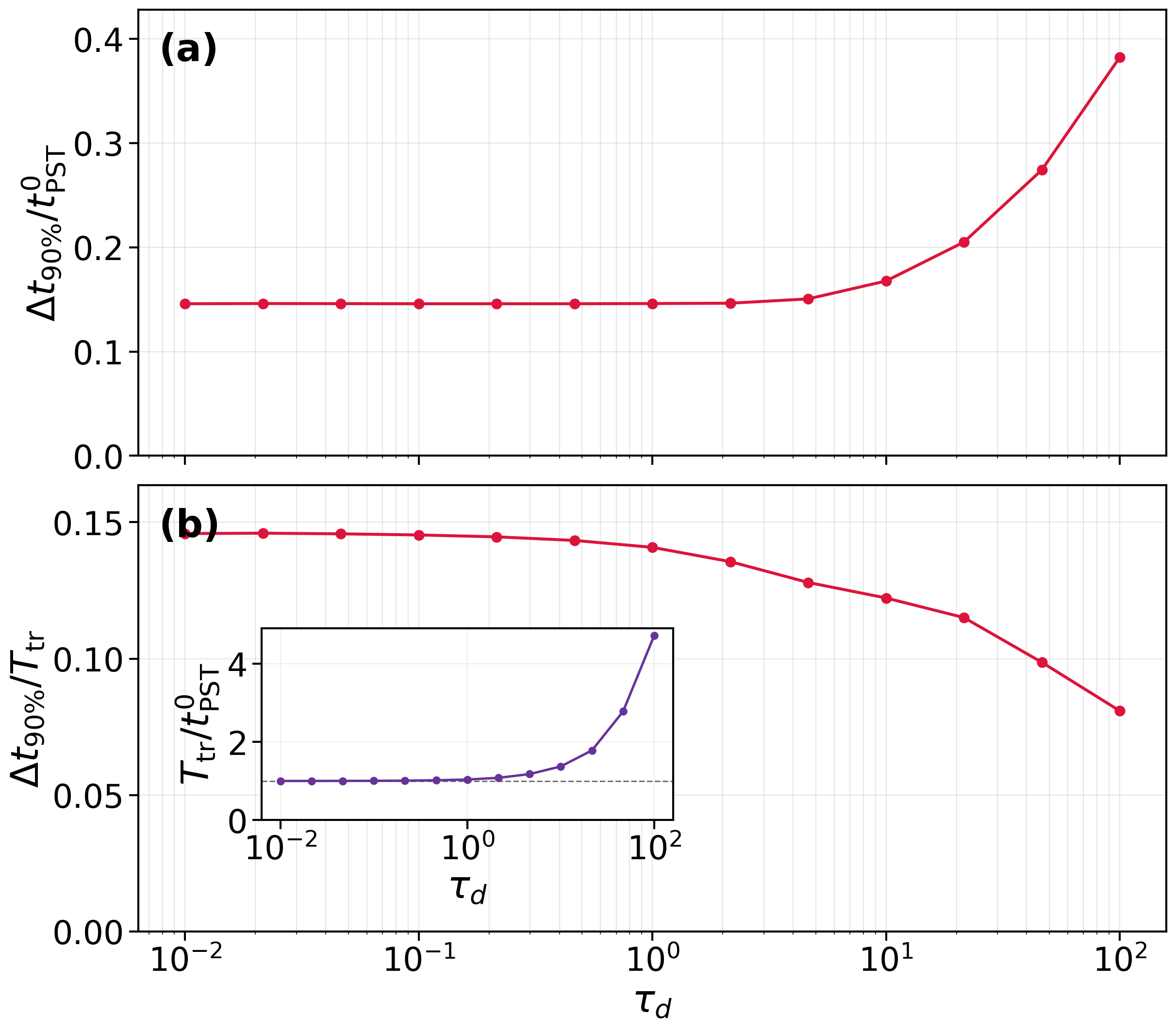}
\captionsetup{justification=raggedright,singlelinecheck=false}
\caption{Panel (a): average time duration $\Delta t_{90\%}$ corresponding to $P_N \geq 0.9$, in units of $t^{0}_{\mathrm{PST}}$, versus the depression timescale $\tau_d$, at fixed $U=0.5$ ($N=9$). Panel (b): the same time interval normalised by the transfer time, $\Delta t_{90\%}/T_{\mathrm{tr}}$. Each data point is averaged over three periods after discarding the first (transient) period, with $\Delta t_{90\%}$ and $T_{\mathrm{tr}}$ taken from the same cycles. The $\tau_d$ axis is logarithmic. Feedback on $Q_5$, $\Omega=0.05$. Inset: $T_{\mathrm{tr}}/t^{0}_{\mathrm{PST}}$ vs $\tau_d$ for the same $T_{\mathrm{tr}}$ values as in main panel. }
\label{fig:tau1}
\label{fig:tau2}
\end{figure}

As demonstrated in Fig.~\ref{fig:memory_N9}, depression can be used as a handle to tune the transfer time at which information is delivered at the output site $Q_N$. 
We find that the period stabilises after the first transfer, with $T_{\mathrm{tr}}$ increasing monotonically with $\tau_d$, see inset in Fig.~\ref{fig:tau2}. This tunability may be of help for example for synchronising the information transfer with other operations within a larger processor.

The duty cycle, i.e. the reliable ($P_N \ge 0.9$) readout time window $\Delta t_{90\%}$ for each period, can be observed in Fig.~\ref{fig:memory_N9} (notice the different scales on the $x$-axis), where $P_N \ge 0.9$ is highlighted by pink vertical bands.
It increases with $\tau_d$ in absolute terms, see panel (a) of Fig.~\ref{fig:tau2}, while decreasing when rescaled by the corresponding $T_{\mathrm{tr}}$ (panel b). This relative reduction of the duty cycle may be seen as a  second way in which depression tries to hinder information recovery in the quantum set-up.

The upper panel (a) of Fig.~\ref{fig:tau1} shows that the readout time window $\Delta t_{90\%}$, estimated by averaging over three consecutive periods after the transient, stays essentially constant throughout the standard PST regime ($\tau_d\lesssim 1$), at the unperturbed-chain value $\Delta t_{90\%}\approx 0.146\,t^{0}_{\mathrm{PST}}$, and then grows once depression sets in: here the depleted couplings, governed by the blue curve in Fig.~\ref{fig:memory_N9}, slow the excitation transfer. The decrease of $\Delta t_{90\%}/T_{\mathrm{tr}}$ for $\tau_d\gtrsim 1$ shows the transition between standard PST and a delocalisation regime. 

In the lower panel (b) of Fig.~\ref{fig:tau2}, $\Delta t_{90\%}/T_{\mathrm{tr}}$ corresponds to the time-per-period the excitation is localised on any of the end sites by more than 90\% and, as such, it is a measure of the excitation's localisation. We note that while in the chain bulk (orange line in  Fig.~\ref{fig:memory_N9}), the excitation is delocalised over several sites.
 
The impact of varying $U$ for fixed $\tau_d$ is shown in Appendix~\ref{app:U_duration}.

\subsection{\label{sec:measurement_location_effects}Effect of the feedback site}
The choice of feedback location in our protocol determines the dynamics of the spin chain. Specifically, in a PST chain with static couplings as defined in Eq.~(\ref{eq:PST}), the excitation-probability dynamics of the inner qubits differ qualitatively from those at the ends of the chain. We demonstrate how this feature can be exploited to switch between the delocalisation and a localisation regime, and to modify the period of the chain.

Under negligible depression ($\tau_d = 0.01$), no significant change in the dynamics is expected when choosing different feedback sites: in this regime, the time evolution of $r(t)$ is primarily governed by the first term of Eq.~(\ref{eq:r_dynamics1}), so, given $r(0)=1$,  $r(t)\approx 1$ independently of feedback site. Numerical results confirm this expectation.
However, the strong-depression dynamics is dominated by the stochastic term in  Eq.~(\ref{eq:r_dynamics1}), that is by  $P_j(t) $, and hence it can be deeply influenced by the choice of feedback site $j$.

\begin{figure}
    \centering
    \includegraphics[width=1\linewidth]{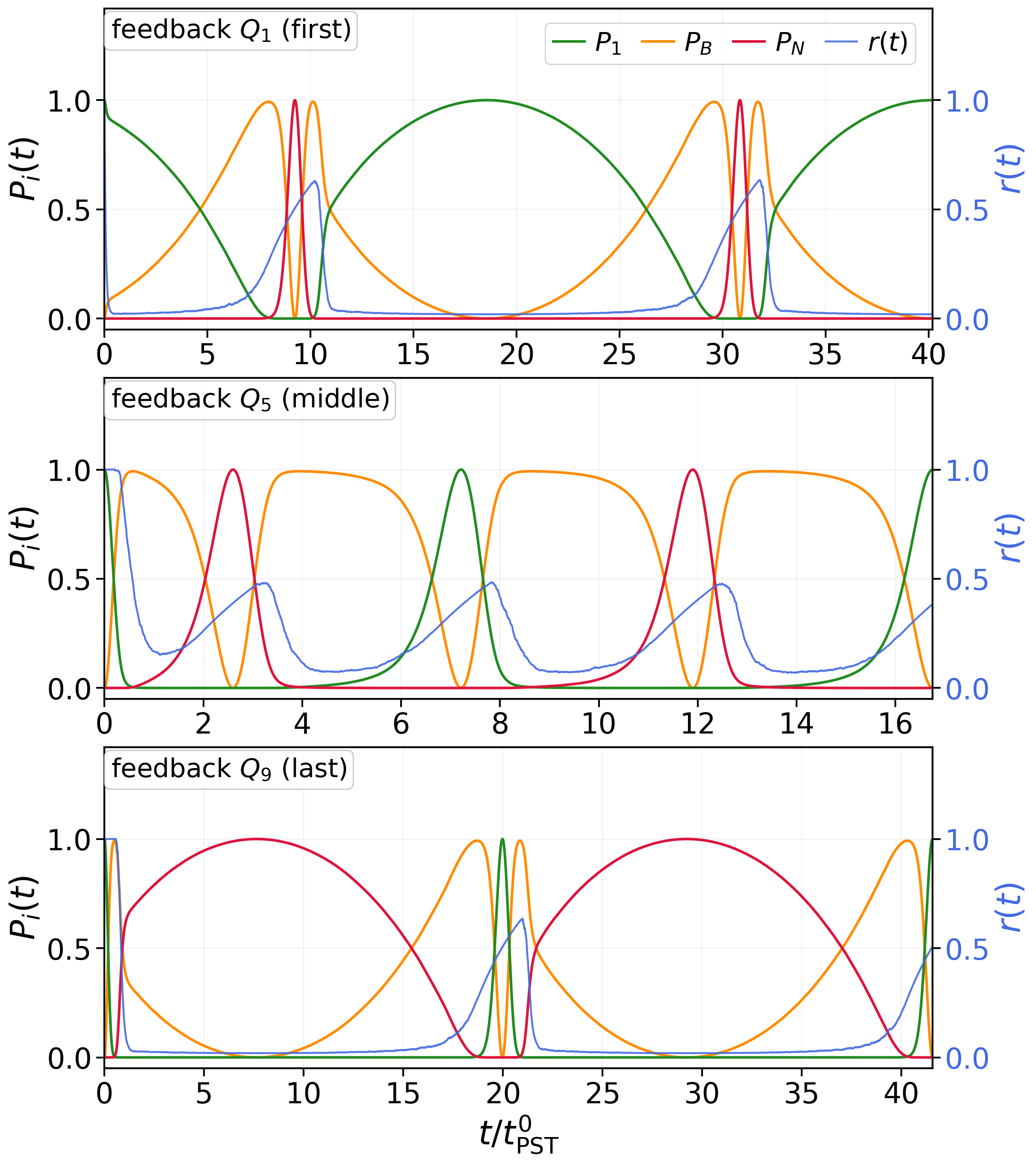}
    \captionsetup{justification=raggedright,singlelinecheck=false}
\caption{Effect of the feedback site on the $N=9$ chain: $P_1$, $P_B$, $P_N$ and $r(t)$ shown over the first two
recurrence periods of each panel. Feedback on the input end $Q_1$ (top), the central qubit $Q_5$ (middle), and the output end $Q_9$ (bottom). At $\tau_d = 100$ central feedback delocalises the excitation while end feedback localises it and dilates the period. All three rows use the same sequence of uniform draws $x_m$ from Eq.~(\ref{eq:s_update}), so the feedback site is the only difference between them; the resulting spike trains still differ, since the firing probability depends on the population of the chosen site. Parameters: $U = 0.5$, $\Omega = 0.05$.}
    \label{fig:measurements}
\end{figure}

In Fig.~\ref{fig:measurements}, we compare the excitation-probability dynamics of the $N=9$ chain when the feedback is applied to the input end $Q_1$, the central qubit $Q_5$, and the output end $Q_9$. 
At $\tau_d=100$ feedback on the central qubit (middle panel) induces the delocalisation regime. Without any change in other parameters, feedback on an end site ($Q_1$ or $Q_9$) instead localises the excitation on that site for most of the time, and increases the period of the system. In all cases, the dynamics remain periodic.

By inducing localisation on the output end, feedback on $Q_9$ improves the conditions for measuring the excitation at the output, or for further transferring it, for example via a SWAP gate, to a different quantum computational array~\cite{Amico:2006}. At the other extreme, feedback on the input end $Q_1$ strongly inhibits transfer, both by localising the excitation on $Q_1$ for most of the time and by reducing the fraction of each period in which the output population is high. These effects are directly linked to the presence of significant synaptic depression, as demonstrated by the corresponding values of $r(t)$ (blue curves).

 When compared to the classical model, the qubit's excited and ground states would correspond to neuronal firing (1) and non-firing (0), respectively, and the continuous population $\langle \sigma^+_i \sigma^-_i \rangle$ plays the role of the firing rate in the feedback loop that drives the depression variable $r(t)$. Changing the feedback site therefore alters the statistics of the stochastic variable $s(t)$, analogously to how changing which neuron's firing rate drives a synapse modifies the resulting plasticity dynamics. The reason different feedback sites produce qualitatively different behaviour here is rooted in the quantum dynamics: under PST couplings, inner and end qubits have distinct population profiles.

\subsection{\label{sec:period_scaling}Scaling of the period with chain length}

A natural question for the large-$N$ setting is how the dilated period scales with the chain length at fixed depression. We inject the excitation on $Q_1$ and record the time of each subsequent revival of $P_1$, stopping after six of them. The transient interval from $t=0$ to the first revival is discarded. The period
is then the mean of the five intervals between the six recorded revivals. 
%At $N=9$ and $\tau_d=100$, for example, the first revival falls at $7.21\,t^{0}_{\rm PST}$, against a subsequent period of $9.48\,t^{0}_{\rm PST}$, with the five intervals varying about that mean by $0.15\,t^{0}_{\rm PST}$. 
At $N=9$ and $\tau_d=100$, for example, the first revival falls at $7.21\,t^{0}_{\mathrm{PST}}$, against a subsequent period of $(9.5 \pm 0.2)\,t^{0}_{\mathrm{PST}}$, where the uncertainty is the standard deviation of the five intervals within a single trajectory.

\begin{figure}
    \centering
    \includegraphics[width=1\linewidth]{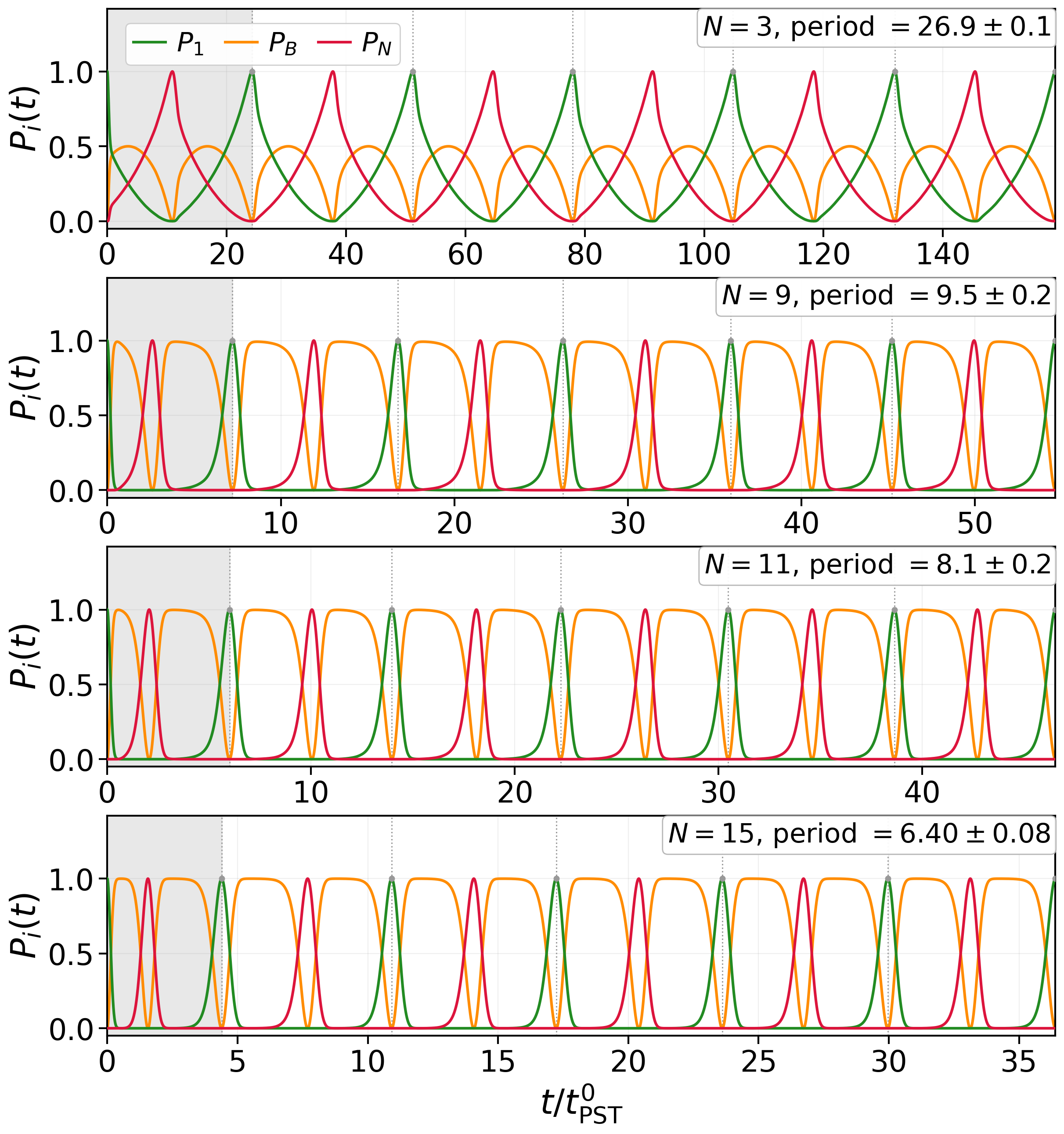}
    \captionsetup{justification=raggedright, singlelinecheck=false}
    \caption{Example trajectories used to extract the recurrence period at $\tau_d=100$ (feedback on the central qubit), for $N=3,\,9,\,11,\,15$. Each panel shows $P_1$ (green), $P_B$ (orange) and $P_N$ (crimson); the dotted lines and dots mark successive revivals of $P_1$, and the shaded band indicates the first (transient) period, which is discarded. The period shortens as $N$ grows.}
    \label{fig:period_examples}
\end{figure}

\begin{figure}
    \centering
    \includegraphics[width=1\linewidth]{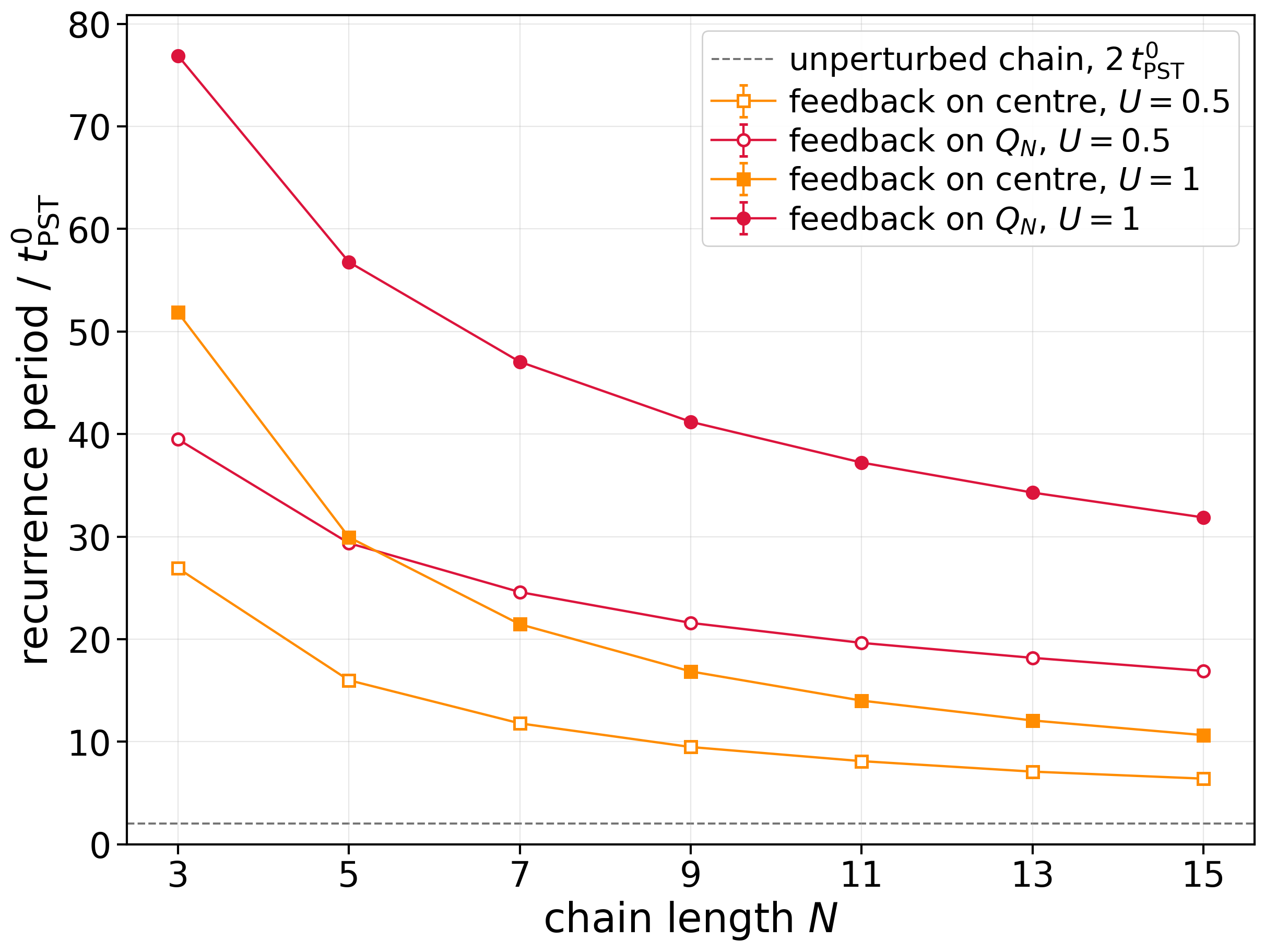}
    \captionsetup{justification=raggedright, singlelinecheck=false}
    \caption{Recurrence period of $P_1$ as a function of chain length $N$ at $\tau_d = 100$, for feedback on the central qubit (orange squares) and on the end qubit $Q_N$ (crimson circles), with $U = 0.5$ (open symbols) and $U = 1$ (filled symbols). By mirror symmetry, feedback on $Q_1$ gives the same steady period as feedback on $Q_N$. The dashed line marks the unperturbed period $2t^{0}_{\rm PST}$. Each point is the mean of five revival intervals of a single trajectory, the first (transient) interval being discarded; error bars are smaller than the symbols. The period decreases with $N$ but remains well above the unperturbed value: at $N = 15$ it is $6.4\,t^{0}_{\rm PST}$ for central feedback with $U = 0.5$ and $32\,t^{0}_{\rm PST}$ for end feedback with $U = 1$, that is $3.2$ and $16$ times the unperturbed period $2t^{0}_{\rm PST}$.}
    \label{fig:period_scaling}
\end{figure}

Representative trajectories for other $N$ are shown in Fig.~\ref{fig:period_examples}, and the resulting trend in Fig.~\ref{fig:period_scaling}. The period decreases monotonically with $N$. For feedback on the central site, a longer chain spreads the excitation over a larger bulk, so the central feedback site sees a smaller peak population, fires fewer spikes, depletes $r$ less, and the dynamics relax back towards the unperturbed recurrence. However, even for longer chains the period can be substantially increased by using $Q_N$ as the feedback site, thereby exploiting the localisation regime of Fig.~\ref{fig:measurements} (bottom panel). Raising $U$ lengthens it further (see also Appendix~\ref{app:U}).

\section{\label{sec:limitations}Discussion and Future Work}

A key difference with respect to the classical model for neural plasticity concerns directionality. In the Tsodyks–Markram framework on which the MBT model builds~\cite{Tsodyks1998,Tsodyks1997}, each synapse is directional, with the postsynaptic neuron playing no role in the short-term dynamics of that synapse, so that the synapse from neuron~$A$ to neuron~$B$ can be strongly depressed while the reverse synapse $B\!\to\!A$ remains at full strength. In biology this directionality is thermodynamically natural: neurotransmitter release is an irreversible, dissipative process, so the synapse acts as a one-way chemical valve. In quantum mechanics, by contrast, for a chain with nearest-neighbour couplings modulated by a common factor, as considered here, the hermiticity of the Hamiltonian enforces reciprocity, and breaking this requires moving beyond closed-system unitary dynamics, for example through engineered dissipation or measurement back-action~\cite{Metelmann2015}. Recent theoretical work on open quantum spin chains with non-reciprocal dissipation has also shown that the dissipation alone can drive a magnetisation current~\cite{Marche2026}; and spin-chain non-Hermitian Hamiltonians have been used to implement local directionality (irreversible absorption at the chain end) in the context of autonomous quantum clocks~\cite{Nelmes:2026}.

The present work retains only the depression component of the MBT model. Including facilitation could be an interesting evolution of this work. Facilitation could be represented by another dynamical variable, $u(t)$, that is incremented by each spike and relaxes to the baseline $U$ on a timescale $\tau_f$, so that the nearest-neighbour coupling carries the product $f(t)=u(t)\,r(t)$. However, our initial results showed no additional regimes. Another way of including facilitation in a different system is explored in Ref.~\cite{torres_romera_2026}, and future work could integrate this in our setting.

The present analysis assumes a pure initial state, which is a good approximation for low working temperatures. Thermal excitations could become relevant for specific hardware implementations.  How these would affect  the competition between recovery and depletion in $r(t)$, and whether the standard PST-delocalisation boundary shifts with temperature, are open questions. We note that the closed-form binary-entropy expressions of Sec.~\ref{sec:mutual_information} rely on the global state being pure, which holds along each stochastic realisation here but would not survive thermal mixing. A finite-temperature treatment is beyond the scope of the present work.

In quantum reservoir computing, spin networks serve as dynamical substrates for temporal information processing~\cite{Fujii2017,MartinezPena2021}. The adaptive coupling in our system, modulated by stochastic feedback and governed by the tunable timescale $\tau_d$, shares features with the nonlinear, history-dependent dynamics that underpin reservoir performance~\cite{Kora2024} and its use might be of interest within this field.

\section{Conclusions}

Building upon the two-qubit quantum neuron model of Torres and Manzano~\cite{Torres:2022}, we have shown that an $N$-qubit PST spin chain with biologically inspired synaptic depression exhibits a very rich dynamical behaviour also due to the presence of a bulk which is absent in the simpler two-qubit setting. By varying the depression time constant~$\tau_d$, the PST period of the chain can be tuned by over an order of magnitude while preserving periodicity, establishing depression as a viable control mechanism for quantum information transfer rates. We quantify the information flow across the chain with the quantum mutual information between the ends of the chain and its bulk. In the single-excitation sector this reduces to  a binary-entropy function of the chain ends' population, which cleanly signals the excitation passing between the ends and the bulk and whose signed difference, whenever the bulk is occupied, identifies which end holds the larger share of the excitation.

A central finding is the appearance of different dynamical regimes governed by the competition between recovery and depletion terms in the depression equation as well as by the feedback site and the release probability $U$. For central site feedback a standard PST regime is recorded at low~$\tau_d$, in which the excitation concentrates for similar per-period time intervals  at the chain ends and in the bulk, while high~$\tau_d$ values lead to a delocalisation regime, in which the wave packet remains most of the time substantially spread across the chain bulk. However, the choice of which qubit drives the feedback variable $s(t)$ may dramatically alter the latter, switching it to a regime in which the excitation remains localised at one of the chain's ends for most of the period.  This feedback-site sensitivity is rooted in the distinct population profiles of inner versus end qubits under PST couplings and has no counterpart in the biological model. The release probability~$U$ provides a further handle: the transfer time~$T_{\mathrm{tr}}$ increases linearly with~$U$, with a slope that  scales linearly with~$\tau_d$ (Appendix~\ref{app:U}). Together, $\tau_d$ and~$U$ offer a two-parameter family of controls that can accelerate or decelerate communication across the chain.

The biological analogy has a natural limit. The sustained periodic revivals are a property of the closed, unitary dynamics of the engineered chain and have no counterpart in real synapses, where short-term depression is essentially a directional one-shot process of depletion followed by recovery. The ``biologically faithful'' regime is therefore the initial transient window analysed in Sec.~\ref{sec:mi_results}, the first input-to-output excitation transfer with the accompanying depletion and recovery of $r(t)$; the later revivals are best viewed as a control handle on the quantum wire.

Our results demonstrate that biologically inspired plasticity mechanisms offer a valuable approach to modulating quantum spin-chain dynamics. This work contributes to the emerging interface between quantum information science and neuroscience-inspired computing~\cite{Pfeiffer2016,Spagnolo2022}.

\begin{acknowledgments}
XL acknowledges support from EPSRC through a Doctoral Training Partnership studentship, grant number EP/W524657/1.
\end{acknowledgments}

\section*{Data Availability Statement}

The data that support the findings of this study, together with the Python code that regenerates every figure from fixed random seeds, will be made openly available upon publication. They are available from the corresponding author upon reasonable request in the meantime.

% =====================================================================
\appendix

\section{\label{app:U}Control via the release probability $U$}

Beyond the depression timescale $\tau_d$,  the baseline release probability $U$ provides an additional control over the chain dynamics. Here we present the dependence of the transfer time and of the
high-excitation window on $U$; all results are for feedback on the central qubit $Q_5$ and $N=9$.

% =====================================================================
\subsection{\label{app:U_transfer}Impact of $U$ on the transfer time}

We define $T_{\mathrm{tr}}$ operationally and consistently with the main text, as it would be measured. Let $\hat t_0=0$ and let $\hat t_n$ ($n\geq1$) be the $n$-th revival of $P_1$; cycle $n$ is the round trip $[\hat t_n,\hat t_{n+1}]$, and $\tilde t_n$ is the maximum of $P_N$ within it. The transfer time of cycle $n$ is

\begin{equation}
  T^{(n)}_{\mathrm{tr}}=\tilde t_n-\hat t_n .
  \label{eq:Ttr_def}
\end{equation}

Since the chain follows the unperturbed evolution at the rescaled time $\Theta$ (Sec.~\ref{sec:Periodic}), these maxima occur at $\Theta(\hat t_n)=2n\,t^{0}_{\rm PST}$ and $\Theta(\tilde t_n)=(2n+1)\,t^{0}_{\rm PST}$, so $\tilde t_n$ is exactly the arrival time of Eq.~(\ref{eq:Theta_condition}). The $n=0$ term, the first transfer from $t=0$, is the transient and is discarded, and, for a single stochastic trajectory,

\begin{equation}
  T_{\mathrm{tr}}=\frac{1}{K}\sum_{n=1}^{K}T^{(n)}_{\mathrm{tr}},
  \qquad K=3 .
  \label{eq:Ttr_avg}
\end{equation}

\begin{figure}
\includegraphics[width=0.45\textwidth]{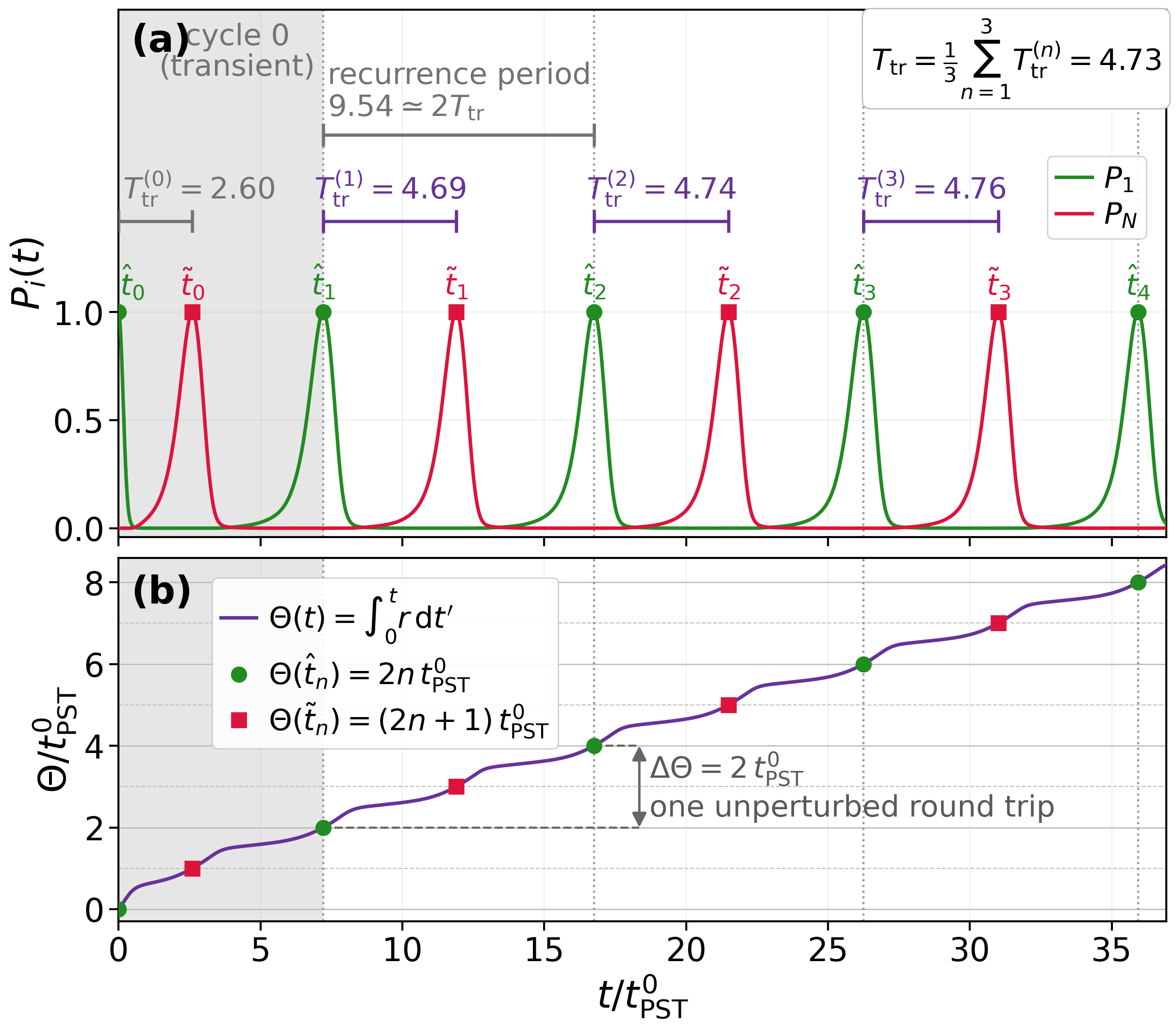}
\captionsetup{justification=raggedright,singlelinecheck=false}
\caption{Definition of the transfer time on a single trajectory ($\tau_d=100$, $U=0.5$, feedback on $Q_5$; the trajectory of Fig.~\ref{fig:memory_N9}). (a) $P_1$ (green) and $P_N$ (crimson). Circles mark the departures $\hat t_n$, the revivals of $P_1$ ($\hat t_0=0$); squares mark the arrivals $\tilde t_n$, the maxima of $P_N$ within each cycle $[\hat t_n,\hat t_{n+1}]$ (dotted lines). The length of a cycle is the recurrence period of Sec.~\ref{sec:period_scaling},
$\simeq 2T_{\mathrm{tr}}$ for central feedback. Brackets show $T^{(n)}_{\mathrm{tr}}=\tilde t_n-\hat t_n$, Eq.~(\ref{eq:Ttr_def}); cycle 0 (shaded) is the transient and is discarded,
and $T_{\mathrm{tr}}=4.73\,t^{0}_{\rm PST}$ is the mean over cycles 1 to 3, Eq.~(\ref{eq:Ttr_avg}). (b) Rescaled time $\Theta(t)=\int_0^t r(t')\,\mathrm{d}t'$, which advances unevenly in $t$ but reaches $2n\,t^{0}_{\rm PST}$ exactly at each departure and
$(2n+1)\,t^{0}_{\rm PST}$ at each arrival, Eq.~(\ref{eq:Theta_condition}). Times in units of $t^{0}_{\rm PST}$; $\Omega=0.05$.}
\label{fig:Ttr_def}
\end{figure}

For central feedback the steady cycle is mirror symmetric, so the recurrence period of Sec.~\ref{sec:period_scaling} is $\simeq 2T_{\mathrm{tr}}$. This construction is illustrated in Fig.~\ref{fig:Ttr_def}.

\begin{figure}
\includegraphics[width=0.45\textwidth]{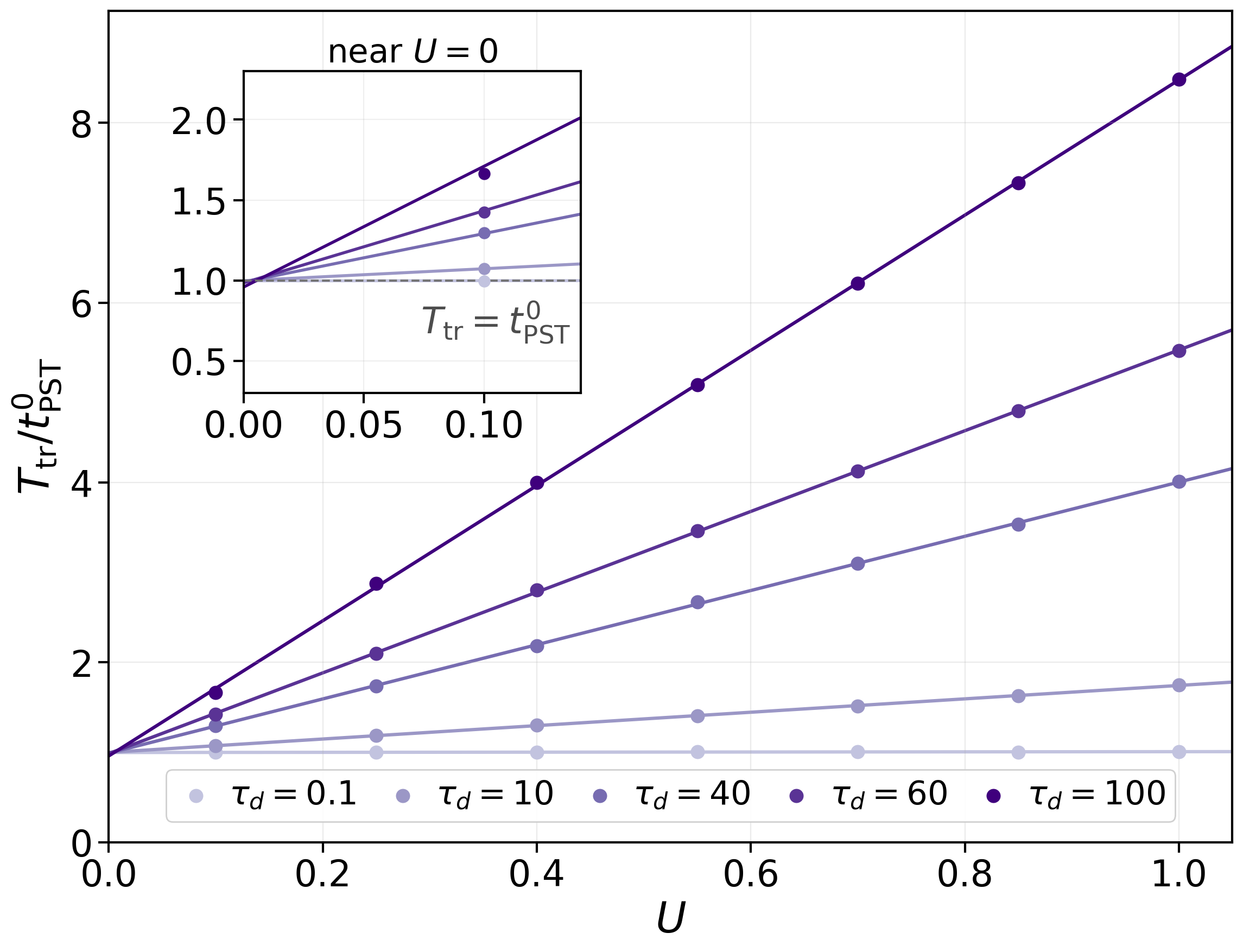}
\captionsetup{justification=raggedright,singlelinecheck=false}
\caption{Effect of $U$: transfer time $T_{\rm tr}$ between $Q_1$ and $Q_N$ versus $U$ for different $\tau_d$ ($N=9$). Each point is the mean over six stochastic trajectories, each averaged over the three transfer cycles that follow the first (transient) cycle; lines are least-squares fits $T_{\rm tr} = a + bU$. The inset magnifies the region near $U=0$, where every curve approaches the unperturbed value $T_{\rm tr}=t^{0}_{\rm PST}$. Feedback on $Q_5$, $\Omega = 0.05$. Here small deviations are due to the stochastic nature of the averaged curves. 
}
\label{fig:U0a}
\end{figure}

So defined, $T_{\mathrm{tr}}$ increases linearly with $U$, with a slope that depends on $\tau_d$. This relationship is illustrated in Fig.~\ref{fig:U0a}, where each point is the mean over six stochastic
trajectories and a least-squares linear fit has been applied.

At $U=0$ the depletion term vanishes, so $dr/dt = (1-r)/\tau_d$ with $r(0)=1$ gives $r(t)=1$ for all $t$, independent of $\tau_d$. The chain is then unperturbed and transfers in the mirroring time $t^{0}_{\rm PST}$, set by $\Omega$ alone and independent of $N$, so every curve in Fig.~\ref{fig:U0a} shares this intercept as $U\to0$.

\begin{figure}
\includegraphics[width=0.45\textwidth]{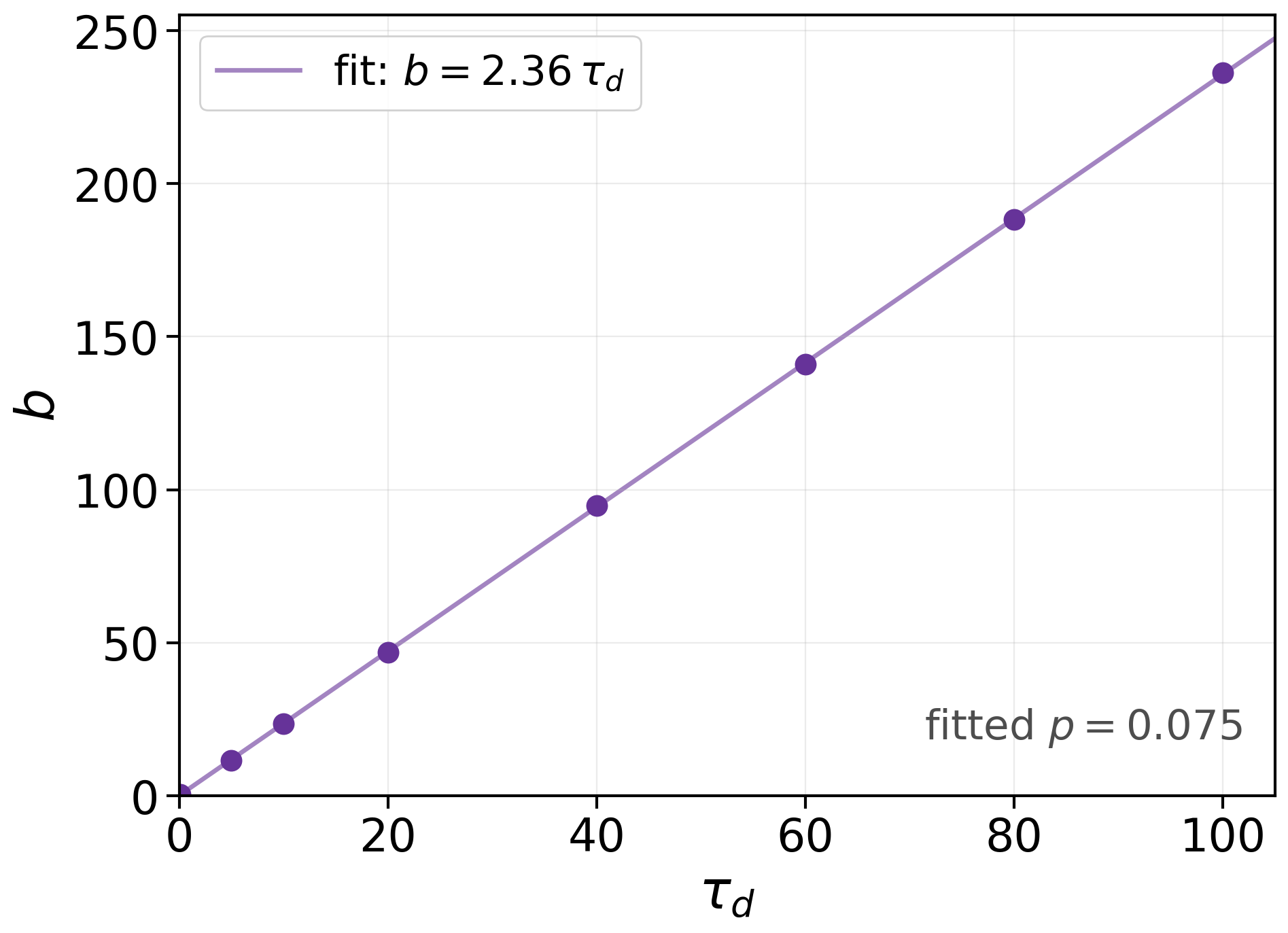}
\captionsetup{justification=raggedright,singlelinecheck=false}
\caption{Coefficient $b$ from the fits $T_{\rm tr}=a+bU$ of
Fig.~\ref{fig:U0a}, versus $\tau_d$ ($N=9$), and so inheriting the same six-trajectory averaging. The line is a least-squares fit through the origin, $b=p\,t^{0}_{\rm PST}\,\tau_d$ with fitted $p=0.075$, in agreement with the analytical value $p=\binom{8}{4}^2/4^8\simeq0.0748$.}
\label{fig:U0b}
\end{figure}

For $U>0$ the resource is depleted and the transfer is slower. Over the range studied here the slowdown is captured by

\begin{equation}
  T_{\rm tr}(U,\tau_d) = t^{0}_{\rm PST}\left(1 + p\,\tau_d\,U\right),
  \label{eq:Ttr_full}
\end{equation}

with $p$ a constant determined from the fit in Fig.~\ref{fig:U0b}. This relation follows from a simple balance: once the dynamics is periodic, the resource used up while the feedback site fires must equal the resource recovered in each cycle. The constant $p$ has a simple meaning. Averaging Eq.~(\ref{eq:r_dynamics1}) over one steady cycle, with $s$ replaced at each instant by its mean, the population $P_M$ of the central feedback site, brings in the average of $r\,P_M$. Since $\mathrm{d}\Theta = r\,\mathrm{d}t$, one steady cycle is exactly one unperturbed round trip in $\Theta$, so $p$ is the average of $P_M$ over one unperturbed round trip. Using the closed-form PST occupation probabilities, this gives $p=\binom{8}{4}^2/4^8\simeq0.0748$ for $N=9$. In Ref.~\cite{Nikolopoulos2004} the site amplitudes of the PST chain take a binomial form, so that for $N=9$ the population of the central site is
\begin{equation}
P_5(t) = \binom{8}{4}\cos^{8}(\Omega t)\,\sin^{8}(\Omega t)
       = \frac{35}{128}\,\sin^{8}(2\Omega t),
\label{eq:P5}
\end{equation}
whose time average is $p$. The steady transfer time therefore depends on $\tau_d$ and $U$ only through their product.

Equation~(\ref{eq:Ttr_full}) predicts the transfer time to increase linearly with both $\tau_d$ and $U$, so that large values of $\tau_d$ or of $U$ can significantly increase the time required for excitation transfer between the ends of the chain.

In Fig.~\ref{fig:U0b}, we plot the slope (coefficient $b$) for different values of $\tau_d$, based on the linear relation $T_{\mathrm{tr}} = a + bU$. The figure reveals a linear relationship between $\tau_d$ and the coefficient $b$, namely $b = p\,t^{0}_{\rm PST}\,\tau_d$ with $p \approx 0.075$, which is the constant appearing in Eq.~(\ref{eq:Ttr_full}). As a check, at $\tau_d = 100$ and $U = 0.5$ this gives $T_{\rm tr} = t^{0}_{\rm PST}\,(1 + 0.075 \times 100 \times 0.5) = 4.75\,t^{0}_{\rm PST} \approx 149$, corresponding to a recurrence period $2T_{\rm tr} \simeq 9.50\,t^{0}_{\rm PST}$, consistent with the value $(9.5 \pm 0.2)\,t^{0}_{\rm PST}$ measured at $\tau_d = 100$ in Sec.~\ref{sec:period_scaling}.

\subsection{\label{app:U_duration}High-excitation duration versus $U$}

\begin{figure}
\includegraphics[width=\linewidth]{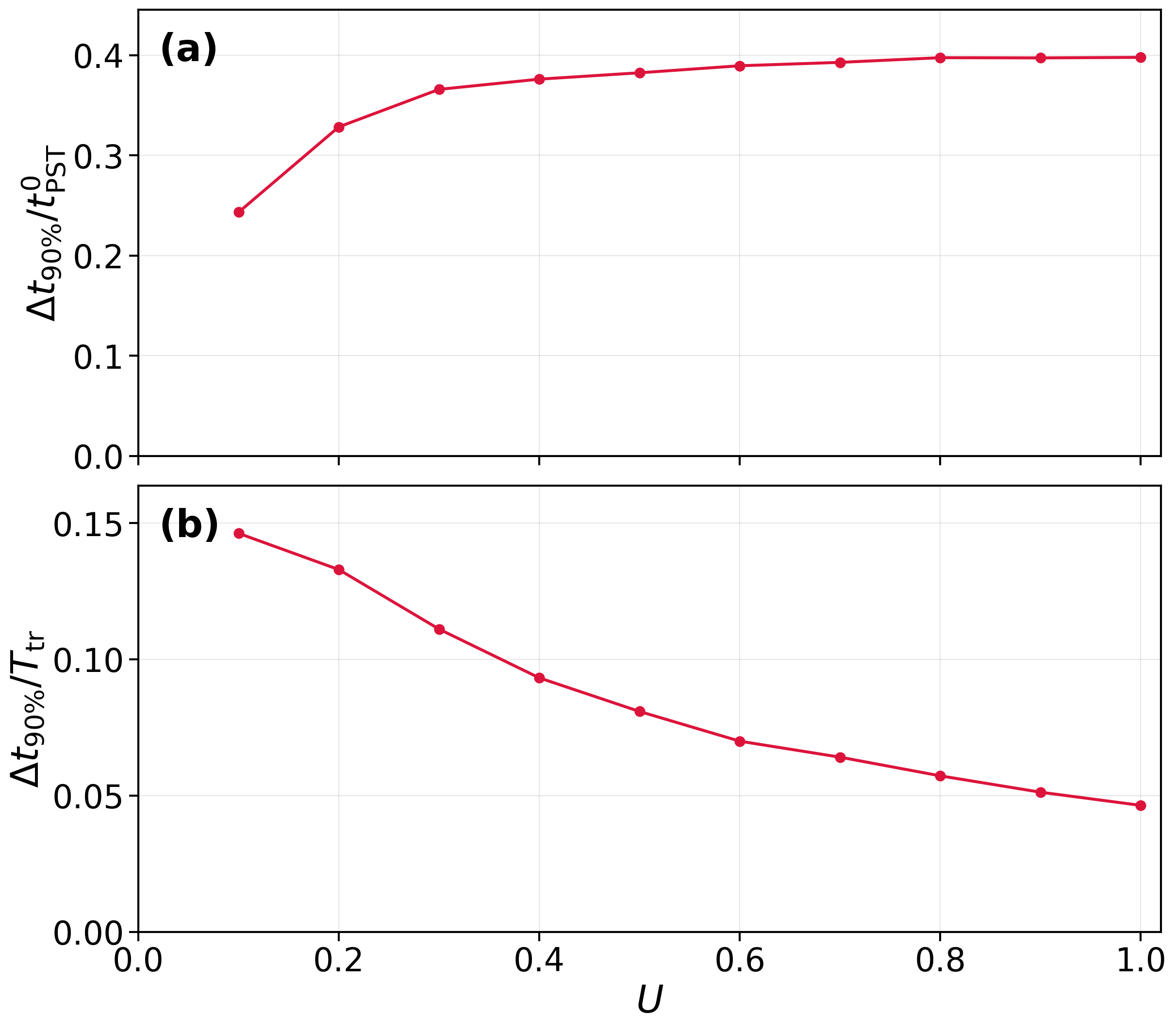}
\captionsetup{justification=raggedright,singlelinecheck=false}
\caption{(a) Average time duration $\Delta t_{90\%}$ of the high-excitation intervals of the output end $Q_N$ (where $P_N \geq 0.9$), in units of $t^{0}_{\mathrm{PST}}$,
versus the baseline release probability $U$, at fixed $\tau_d=100$ ($N=9$). (b) The same duration normalised by the transfer time,
$\Delta t_{90\%}/T_{\mathrm{tr}}$. Each data point is averaged over three periods after discarding the first (transient) period, with $\Delta t_{90\%}$ and $T_{\mathrm{tr}}$ taken from the same cycles. Feedback on $Q_5$, $\Omega=0.05$.}
\label{fig:U1}
\end{figure}

Figure~\ref{fig:U1}, panel (a), depicts the time interval $\Delta t_{90\%}$, in units of $t^{0}_{\mathrm{PST}}$, during which there is at least a $90\%$ probability of measuring the excitation at the output end $Q_N$, plotted against $U$. This interval can be interpreted as the localisation time of the excitation on that qubit. As $U$ increases, $\Delta t_{90\%}$ grows from $0.24\,t^{0}_{\mathrm{PST}}$ at $U=0.1$ and saturates at about $0.40\,t^{0}_{\mathrm{PST}}$ for $U\gtrsim 0.8$. Panel (b) shows the same interval normalised by the transfer time, $\Delta t_{90\%}/T_{\mathrm{tr}}$, which instead decreases monotonically, from $0.146$ to $0.046$: although the output end stays occupied for longer in absolute terms, the transfer time grows faster, so the readout window becomes a smaller fraction of each transfer.

To summarise, panel (a) shows that each readout window gets longer as $U$ increases. Panel (b) shows that, relative to the transfer time, the window shrinks about threefold. Since the transfer time sets how often a new window appears, larger $U$ gives longer windows that come round much less often, so the output can be read for a smaller share of the time overall.

%\nocite{*}
\bibliography{aipsamp}
% Produces the bibliography via BibTeX.

\end{document}